\documentclass[pre,aps,twocolumn]{revtex4-2}
\usepackage{amsfonts}
\usepackage{times}
\usepackage{amsmath, amsthm}
\usepackage[colorlinks=true,citecolor=blue]{hyperref}
\usepackage[final]{graphicx}
\usepackage{amssymb, algorithm, algpseudocode}
\algnewcommand\algorithmicforeach{\textbf{for each}}
\algdef{S}[FOR]{ForEach}[1]{\algorithmicforeach\ #1\ \algorithmicdo}
\usepackage[title]{appendix}
\usepackage{xcolor,comment}

\newcommand{\RR}{\mathbb R}
\newcommand{\PP}{\mathcal P}
\newcommand{\GG}{\mathcal G}

\newcommand{\kapp}{\kappa}
\usepackage{booktabs}
\newtheorem{theorem}{Theorem}
\newtheorem{proposition}[theorem]{Proposition}

\begin{document}

\title{Fundamental Site-Centered DNLS States in Two- and Three-Dimensional Lattices: \\ A Comparative Study}

\author{P. G. Kevrekidis}
\affiliation{Department of Mathematics and Statistics, University of Massachusetts Amherst, Massachusetts 01003-4515, USA}
\affiliation{Department of Physics, University of Massachusetts Amherst, Massachusetts 01003-4515, USA}
\author{Su Yang}
\affiliation{College of Mathematics and Statistics, Chongqing University, Chongqing 401331, China}
\date{\today}

\begin{abstract}
    We examine fundamental, site-centered standing waves of the focusing cubic discrete nonlinear Schr\"odinger (DNLS) equation on two- and three-dimensional lattices. The two-dimensional geometries are square, triangular, honeycomb, Kagome, and Lieb; in three dimensions we consider simple cubic, body-centered cubic, face-centered cubic, diamond, and pyrochlore lattices. We normalize the dispersion and power to enable a comparison in common continuum units. An anti-continuum expansion relates the power to the frequency and establishes spectral stability near that limit. Newton continuation, together with computations of the power-frequency derivative, identifies Vakhitov--Kolokolov (VK) turning points on large finite lattices. For most branches we observe a single power minimum, with representative spectral calculations consistent with stability on the large-frequency side and instability on the small-frequency side. In the Lieb lattice, whose graph Laplacian includes a degree-dependent onsite term, the two inequivalent site types give distinct solitary-wave families. The hub-centered branch exhibits three VK extrema and additional eigenvalue crossings, yielding five changes between spectral stability and instability in the investigated range. The rim-centered branch displays one stability switch and an additional crossing that increases the number of unstable modes. These results illustrate how lattice geometry, including the coordination-dependent onsite term in the graph-Laplacian model, affects the stability of fundamental localized modes between the highly discrete and long-wavelength regimes.
\end{abstract}

\maketitle


\section{Introduction}
The discrete nonlinear Schr\"odinger (DNLS) equation has been one of the
workhorses of the study of localization and transport of nonlinear waves in spatially
periodic media~\cite{Kev2009}.  In its simplest form, the equation combines nearest-neighbor
linear coupling with an onsite cubic nonlinearity.  The competition between these
two terms produces localized standing waves, often referred to as discrete
solitons (despite the model's non-integrability).  The discreteness of the medium affects the
existence, stability and mobility of these structures, as discussed in the early
work on discrete breathers~\cite{FlachWillis1998} and in the subsequent development
of discrete solitons, especially in the context of nonlinear optics~\cite{Eisenberg1998,Christodoulides2003,Lederer2008}.

Waveguide arrays provide one of the most canonical physical realizations of the underlying
coupled-mode equations.  The transverse arrangement of the guides determines
which field amplitudes can exchange power, while the Kerr effect ensures the presence of
a nonlinear contribution.  The experimental observation of discrete spatial
solitons~\cite{Eisenberg1998} was followed by a variety of one- and two-dimensional
photonic array experiments, as well as by systematic studies of lattice-induced localization and
beam steering~\cite{Christodoulides2003,Lederer2008}.
Parallel mathematical developments formulated a robust theoretical framework
for understanding both fundamental and excited solitonic states of
the system~\cite{Kev2009,Pelinovsky2011}.
In atomic systems, optical
lattices allow the corresponding coupling and nonlinear effects to be explored
with Bose--Einstein condensates, as was systematically illustrated in~\cite{alfimov}
and reviewed in~\cite{Morsch2006}.  These
physical realizations have made it natural to examine DNLS models on geometries
of increasing complexity. The experimental interest in discrete solitons remains
particularly timely:
single-site and multisite bright matter-wave solitons have
recently been observed with attractively interacting cesium condensates in an
optical accordion lattice~\cite{Cruickshank2025}, and discrete optical solitons
have been observed in an optically induced lattice in warm rubidium atomic
vapor~\cite{Vulic2026}. Although these platforms involve additional physical
effects beyond the conservative cubic DNLS, the latter remains a
fertile playground for their understanding, while they also illustrate the continuing
relevance of localization and its dependence on lattice coupling and geometry.

The geometry of the lattice enters in several ways.  Square and triangular
arrays already have different coordination numbers and dispersion relations.
Early multidimensional DNLS studies  examined fundamental solitons~ in
triangular and honeycomb lattices~\cite{KevrekidisMalomedGaididei2002} and the
existence, stability and dynamics of multisite and vortex configurations on such
non-square geometries~\cite{Law2008}. A recent review surveys multidimensional
solitons and vortices in discrete and semi-discrete systems~\cite{Malomed2024}.
Honeycomb lattices have two sites per primitive cell, and optical honeycomb
potentials have been used to probe their band structure with ultracold
atoms~\cite{Tarruell2012}.  Kagome lattices are of interest because of their
triangular motifs and geometric frustration; their optical-lattice realization
was demonstrated by~\cite{Jo2012}.  The Lieb lattice is another flat-band geometry of particular interest in this context.  Its degree-four hubs and degree-two rims
are inequivalent, and its linear spectrum contains a flat band.  Localized
flat-band states were observed in photonic Lieb
lattices~\cite{Vicencio2015,Mukherjee2015}, while the experiments of~\cite{Taie2015} addressed the coherent preparation and localization
of atomic wave packets in an optical Lieb lattice.  The dependence of linear diffraction on the excited site within a Lieb unit
cell has also been demonstrated experimentally~\cite{GuzmanSilva2014}. The
interplay of flat bands and nonlinearity has been investigated through discrete
flat-band solitons in Kagome lattices~\cite{VicencioJohansson2013}, gap modes in
dimerized Lieb lattices~\cite{Belicev2017}, and the mobility of compact solitons
in uniform Lieb lattices~\cite{RealVicencio2018}. The recent work of~\cite{ShiParker2026} establishes a stability criterion for minimal compact
solitons in nonlinear multilattices. These studies complement
the present investigation of positive, site-centered branches continued from the anti-continuum (AC) limit toward the long-wavelength regime.

In line with the above discussion, another broad and recent source of
interest in such lattices has been  associated with the interplay of
lattice geometry, band topology and nonlinearity. In particular, synthetic gauge
fields and spin--orbit coupling can give rise to topological phases in the Lieb
lattice~\cite{Goldman2011}; topological photonics provides a broader framework
for these phenomena~\cite{Ozawa2019}. Nonlinear waveguide experiments have
observed Floquet solitons in a topological band gap~\cite{MukherjeeRechtsman2020},
and theoretical work has recently explored edge solitons in extended, helically
modulated Lieb lattices~\cite{Ma2026}. The graph Laplacian studied here is distinct from these topological-band models. {The work of~\cite{Belicev2017} studied nonlinear gap
and compact ring modes in dimerized Lieb lattices, where alternating bond
strengths open gaps in the linear spectrum. 
On the other hand,~\cite{RealVicencio2018}
examined not only compact-mode mobility but also the power-frequency curves
and stability of both inequivalent fundamental site-centered branches.
Their main calculations use equal onsite propagation constants, although
they also briefly considered a binary onsite modulation in connection with
compact-mode mobility. In contrast, the graph Laplacian considered here
uses equal nearest-neighbor couplings and introduces an onsite term
proportional to the local coordination number (four at a hub and two at
a rim). Unlike in lattices with a single coordination number, this term
{\it cannot} be absorbed into a uniform frequency shift. Our focus is on the
positive fundamental branches for this specific coordination-dependent
detuning, and in particular on the multiple stability intervals and the
additional real eigenvalue pairs of the hub-centered branch.}
The scope of our present study is to
investigate the role of graph connectivity and site equivalence in the graph-Laplacian model. In particular, realizing this model with equal nearest-neighbor couplings in a Lieb waveguide array requires an appropriate relative onsite detuning between the hub and rim sites; equal onsite propagation constants would instead give the adjacency-only model.

Three-dimensional geometries add further opportunities for studying the role of
connectivity.  Simple-cubic, bcc and fcc lattices provide useful benchmarks for
different coordination numbers.  Diamond and pyrochlore networks have several
sites in a conventional cell and exhibit tetrahedral motifs.  Kagome and
pyrochlore are familiar examples of line-graph lattices, whose flat-band
structure has motivated studies ranging from photonic systems to electronic
materials~\cite{Leykam2018,Chiu2022}.  More directly,
recent work on the pyrochlore DNLS~\cite{PalmeroRamos2026} has investigated fundamental and vortex solitons as well as compact
nonlinear modes associated with the flat band, including a VK minimum and stability transition for the fundamental branch. The
present work complements that study by comparing the positive single-site branches
of five three-dimensional and five two-dimensional lattices on common continuum
dispersion and physical-power scales, and by resolving the additional stability
(and, especially, instability)
channels that can occur for inequivalent lattice centers.
Given the significant versatility of recent physical experiments such as~\cite{Cruickshank2025},
we believe that this comparative study may stimulate corresponding experimental investigations,
especially given the (relative) simplicity and fundamental nature of such excitations.

There is also a mathematical reason for returning to this problem.  For the
focusing cubic DNLS, the one-site solution is stable in the anti-continuum limit,
where the sites are effectively uncoupled.  The continuum NLS has a rather
different behavior in two and three dimensions.  In two dimensions the cubic
equation is critical, and the power of its Townes solitary wave is invariant
under changes of scale.  In three dimensions the cubic equation is
supercritical, with a power that varies as the inverse square root of the
frequency.  These properties motivate examining the slope of the discrete power curve between the anti-continuum and continuum regimes; in two dimensions the leading continuum power alone does not fix its slope.
Energy thresholds for discrete breathers were studied in Ref.~\cite{kladko}, and excitation thresholds in DNLS were established variationally by Weinstein~\cite{Weinstein1999}.  The stability problem is closely connected with
the celebrated Vakhitov--Kolokolov (VK) and Grillakis--Shatah--Strauss (GSS)
conditions~\cite{VK1973,GSS,StefanovRoss2023}. Here, the objects of comparison
are the positive branches of the power (squared $l^2$ norm) continued as a function
of frequency from an isolated excited site, while they are no longer necessarily
variational ground states at fixed power. In particular, a minimum of power along
one branch need not be a global excitation threshold over all stationary states.

For the square lattice, earlier numerical studies (see Ref.~\cite{Kev2009}) motivate examining whether the VK turning point is exactly at $\Lambda=C$, i.e., at a frequency equal to the square-lattice intersite coupling. Our computations resolve a small difference between the turning point and that value.  We subsequently ask how the threshold
changes across lattice geometries and for higher dimensions.

We rescale the relevant Laplacians and their norms so that they can be compared directly.
We begin with the stationary equations and the normalization, derive the
anti-continuum power expansion and the relevant stability index, and then
present the numerical branches in two dimensions.  The Lieb lattice requires
a more detailed discussion because its hub- and rim-centered families possess
different stability spectra.  Finally we consider the three-dimensional
lattices and their continuum asymptotics.  We indicate throughout which
statements follow analytically and which rely on numerically converged
finite-domain computations. Section II presents the model, Sec.~III develops exact identities and the stability analysis, Sec.~IV presents the numerical comparisons, and Sec.~V summarizes the findings. The appendices provide proofs.

\section{Laplacian Framework, Continuum Limit, and Localized Modes}
Let $G$ denote a $d$-dimensional periodic lattice
with unit nearest-neighbor distance. We define the
discrete Laplacian as
\begin{equation}
(\Delta_G u)_n=\sum_{m\sim n}(u_m-u_n),
\end{equation}
where $m\sim n$ denotes that sites $m$ and $n$ are nearest neighbors. For finite Dirichlet domains we retain the full lattice coordination number and set the amplitudes outside the domain to zero.

For the infinite periodic lattices, in the long-wavelength limit, the lowest dispersion
branch of $-\Delta_G$ is given by
\begin{equation}
\epsilon_{0,G}(k)=D_G|k|^2+O(|k|^4),
\qquad
D_G=\frac{\overline z_G}{2d},
\label{eq:DG}
\end{equation}
where $k$ is the physical wavevector and
$\overline z_G$ is the average number of nearest
neighbors per lattice site. This expression applies
to the lattices considered herein, for which the
nearest-neighbor bond vectors sum to zero at each
site and the long-wavelength dispersion is isotropic.

We consider the same focusing dynamical equation on every lattice, with $C>0$:
\begin{equation}
 i\dot\psi_n=-\frac{C}{D_G}(\Delta_G\psi)_n-|\psi_n|^2\psi_n.
 \label{eq:dnls}
\end{equation}
We seek stationary solutions using the ansatz $\psi_n(t)=e^{i\Lambda t}\sqrt{C}U_n(t)$, where $\Lambda$ is the standing-wave frequency and $U_n(t)$ is complex valued. Substitution into Eq.~\eqref{eq:dnls} yields
\begin{equation}\label{e: dnls after transform}
 i\dot U_n=\Lambda U_n-\frac{C}{D_G}(\Delta_G U)_n-C|U_n|^2U_n.
\end{equation}
A real stationary state $U_n(t)\equiv v_n$ then satisfies
\begin{equation}\label{e: Stationary-state eqn}
 \kappa v_n=\frac{1}{D_G}(\Delta_G v)_n+v_n^3,\qquad \kapp=\frac{\Lambda}{C}.
\end{equation}
We use $\kapp>0$ and follow the branches initiated at a single excited site. The normalization by $D_G$ makes the leading long-wavelength stationary equation for the slowly varying common envelope $Q$ the same for all lattices:
\begin{equation}
 \kapp Q=\nabla^2Q+Q^3                                                   \label{eq:continuum}
\end{equation}
independent of the coordination number.

\begin{figure}[htbp]\centering
\includegraphics[width=.98\linewidth]{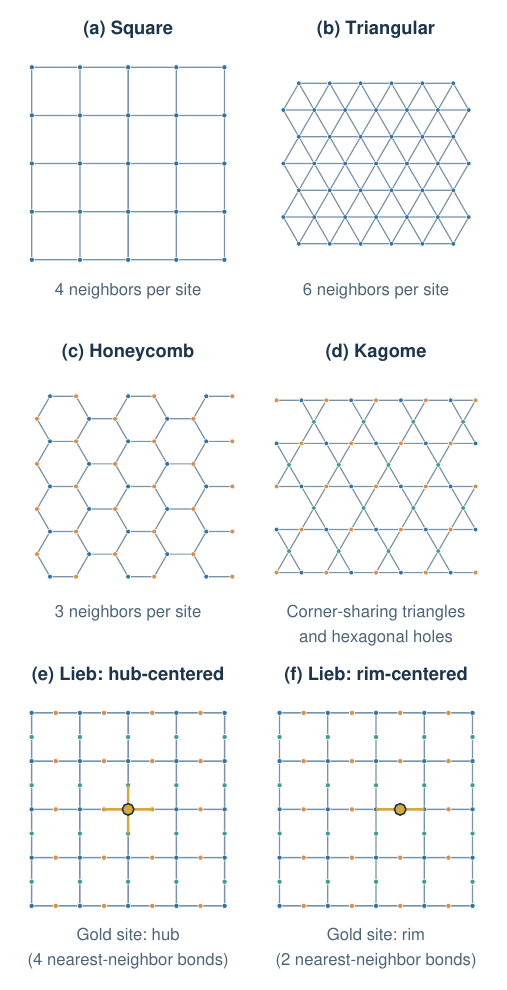}
\caption{Six panels illustrating the five 2D lattice geometries. Panel (a) is a complete $5\times5$
site square with its corner vertices present; panels (b)--(d) show extended triangular,
honeycomb, and Kagome networks, the last as corner-sharing triangles with hexagonal voids.
Panels (e) and (f) display several Lieb unit cells with the inequivalent degree-four hub
and degree-two rim sites, respectively, highlighted in gold together with their actual
nearest-neighbor bonds. All plotted solid bonds have unit physical length.}\label{fig:geom2}
\end{figure}

\begin{figure}[htbp]\centering
\includegraphics[width=.98\linewidth]{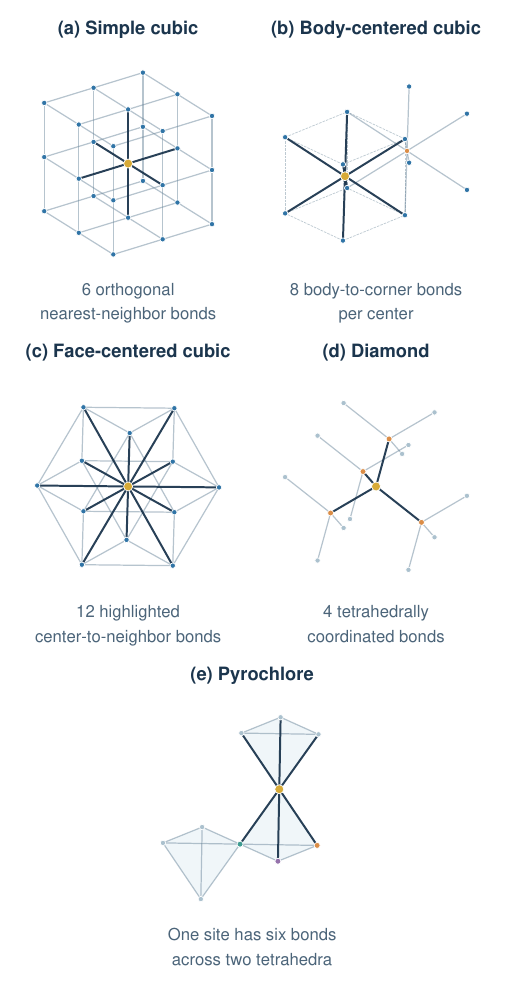}
\caption{Five 3D nearest-neighbor networks, (a) simple cubic,
(b) bcc (body site connected to all eight corners of a conventional cube),
(c) fcc (an oblique, more separated perspective of the 12-site cuboctahedral coordination shell),
(d) diamond (tetrahedral coordination), and (e) pyrochlore (one tetrahedron with two adjacent, corner-sharing tetrahedra).
Dark solid segments highlight the nearest-neighbor bonds of a representative site or motif (all 12 central fcc bonds in (c), and all six bonds of the gold pyrochlore vertex in (e));
lighter solid segments show neighboring connectivity. The dashed cube in (b) is a geometric
cell guide. Every solid segment has unit physical length.}
\label{fig:geom3}
\end{figure}

To account for the different densities of lattice sites,
we introduce the physical area (in 2D) or volume (in 3D)
per lattice site, denoted by $V_G$. This quantity is
obtained by dividing the area or volume of a primitive
unit cell by the number of sites it contains.
We then define the physical power $P_G$ through
\begin{equation}
\frac{P_G}{C}=\PP_G(\kapp)=V_G\sum_{n\in G}v_n^2,
\qquad
\frac{dP_G}{d\Lambda}=\PP_G'(\kapp),
\label{eq:physicalP}
\end{equation}
where the derivative is taken at fixed $C$.
In the one-dimensional setting, relevant considerations have been
presented, e.g., in the work of~\cite{johaub}; see also the summary
of~\cite{Kev2009} which has also considered the higher-dimensional
settings, even though not in the comparative formulation presented herein.
Table~\ref{tab:norm} summarizes the geometric and dispersion characteristics of the two-dimensional (left) and three-dimensional (right) lattices. Figures~\ref{fig:geom2} and \ref{fig:geom3} illustrate their geometries.

\begin{table}[htbp]
\centering\small
\caption{Characteristics of the two-dimensional (left) and three-dimensional (right) lattices with unit nearest-neighbor distance. Here $\overline z_G$ is the average number of nearest neighbors per site, $D_G$ is the effective dispersion coefficient, and $V_G$ is the area (2D) or volume (3D) per site. The abbreviations sc, bcc, and fcc denote simple cubic, body-centered cubic, and face-centered cubic, respectively.}
\label{tab:norm}
\setlength{\tabcolsep}{4pt}
\begin{tabular}{@{}lccc@{\hspace{1.2em}}lccc@{}}
\toprule
\multicolumn{4}{c}{Two dimensions} & \multicolumn{4}{c}{Three dimensions}\\
\cmidrule(r){1-4}\cmidrule(l){5-8}
Lattice & $\overline z_G$ & $D_G$ & $V_G$ & Lattice & $\overline z_G$ & $D_G$ & $V_G$\\
\midrule
Square     & $4$   & $1$   & $1$             & sc        & $6$  & $1$   & $1$\\
Triangular & $6$   & $3/2$ & $\sqrt{3}/2$    & bcc       & $8$  & $4/3$ & $4/(3\sqrt{3})$\\
Honeycomb  & $3$   & $3/4$ & $3\sqrt{3}/4$   & fcc       & $12$ & $2$   & $1/\sqrt{2}$\\
Kagome     & $4$   & $1$   & $2\sqrt{3}/3$   & Diamond   & $4$  & $2/3$ & $8/(3\sqrt{3})$\\
Lieb       & $8/3$ & $2/3$ & $4/3$           & Pyrochlore& $6$  & $1$   & $\sqrt{2}$\\
\bottomrule
\end{tabular}
\end{table}

A periodic graph can have several sites in a (possibly conventional) unit cell without having
several distinct types of vertex.  The mathematically relevant notion is a vertex orbit
under the automorphism group of the infinite graph; a site label inside a cell is not
itself a physical distinction.  For example, a Lieb rim is a degree-two site lying
{between} two hubs.  The horizontal and
vertical rims are related by a quarter-turn.  The degree-four hubs cannot be carried to
rims by an automorphism, so they define genuinely inequivalent centers (Fig.~\ref{fig:geom2}(e,f)).

\begin{proposition}[Symmetry equivalence of site-centered DNLS branches]\label{prop:orbit}
If an automorphism $g$ of a uniform-coupling periodic graph carries vertex $o$ to
vertex $o'$, then the positive single-site branch continued from $o$ at the
anti-continuum limit is mapped to the corresponding branch continued from $o'$.
At any common $\kapp$ for which the corresponding continuations remain related by $g$, the two states have
identical physical power, VK slope, and linearization spectrum.  Different
choices of center within one vertex orbit therefore produce identical
stability thresholds.
\end{proposition}
\begin{proof}
Write $(U_g v)_n=v_{g^{-1}n}$.  Since a graph automorphism preserves all edges,
$U_g$ is unitary on $\ell^2(G)$ and $\Delta_G U_g=U_g\Delta_G$.  Thus
$U_gv$ satisfies the same stationary equation at the same $\kapp$.
The on-site initial excitations are mapped exactly; uniqueness of their
local analytic continuations identifies the two branches near the anti-continuum
limit and, by continuation, wherever the identification persists.  Their
norms and derivatives agree, and
$L_\pm(U_gv)=U_gL_\pm(v)U_g^{-1}$, proving spectral equivalence.
\end{proof}

In particular, Kagome is the line graph of honeycomb, and pyrochlore is the line
graph of diamond~\cite{Chiu2022}; the parent graphs are edge-transitive, so their line
graphs are vertex-transitive.  This explains why all three Kagome basis sites and all
four pyrochlore basis sites are equivalent, despite their nontrivial motifs and flat
bands. Equal coordination numbers alone do not
ensure vertex equivalence for a general graph.

It is worth noting that among the lattices considered, only the Lieb lattice possesses two inequivalent vertex types, giving rise to hub- and rim-centered branches, as can be inferred from Fig.~\ref{fig:geom2}(e,f).

\section{Exact identities, anti-continuum analysis and spectral index}
\subsection{Energy-Power identities}

We define the discrete gradient energy and the quartic
contribution as
\begin{equation}
\GG_G(v)=\frac{1}{2}\sum_{n\in G}\sum_{m\sim n}
(v_m-v_n)^2,\qquad
\mathcal N_G=V_G\sum_{n\in G}v_n^4,
\end{equation}
where the factor of $1/2$ ensures that each nearest-neighbor bond is counted only once. For a finite Dirichlet domain, the gradient sum is taken over the full lattice after extending $v$ by zero outside the domain, so bonds crossing the boundary contribute correctly.
Multiplying the stationary equation
\eqref{e: Stationary-state eqn} by $V_G v_n$
and summing over all lattice sites, we obtain
\begin{equation}
\kapp\PP_G=\mathcal N_G-\frac{V_G}{D_G}\GG_G.
\label{eq:identity1}
\end{equation}
Furthermore, differentiating the stationary equation
with respect to $\kapp$, multiplying by $v_n$,
and summing over all lattice sites, we obtain,
upon using the stationary equation and the
self-adjointness of the discrete Laplacian,
\begin{equation}
\mathcal N_G'=2\PP_G,
\end{equation}
where the prime denotes differentiation with respect
to $\kapp$.

Differentiating Eq.~\eqref{eq:identity1} with respect to $\kappa$ and using this identity gives
\begin{equation}
 {\quad\kapp\PP_G'=\PP_G-\frac{V_G}{D_G}\GG_G'.\quad}
\label{eq:identity2}
\end{equation}
This is a useful exact continuation of the identities (3.12)--(3.13) in
Ref.~\cite{Kev2009}; the relation holds in any dimension and on each of the graphs considered here.
It does not by itself determine the sign of $\PP_G'$ because the edge-energy derivative
remains unknown.

\subsection{A rigorous anti-continuum expansion}

At the AC limit, the configurations considered herein start with a single excited site.
The isolated-site branch is analytically continuable for sufficiently large $\kapp$.
Let $o$ denote the initially excited site, $z_o$ its number of nearest neighbors, $z_j$ the number of nearest neighbors of site $j$, and $T_o$ the number of elementary triangles containing $o$. These local geometric quantities enter the expansion explicitly.

\begin{theorem}[Anti-continuum power law]\label{thm:ac}
For any simple, connected, undirected lattice of bounded coordination number with an initially excited site $o$ and fixed $D_G,V_G>0$, the scaled one-site state $v/\sqrt{\kapp}$ has a unique local real analytic continuation in $(D_G\kapp)^{-1}$ from zero coupling. This defines a positive localized branch $v\in\ell^2(G)$ for all sufficiently large $\kapp$.
Its physical power satisfies
\begin{equation}
 {\displaystyle
 \PP_G(\kapp)=V_G\left[
 \kapp+\frac{z_o}{D_G}
 +\frac{z_o^2-\sum_{j\sim o}z_j+2T_o}{D_G^3\kapp^2}
 +O(\kapp^{-3})\right].}                                      \label{eq:AC}
\end{equation}
In particular $\PP_G'(\kapp)=V_G+O(\kapp^{-3})>0$ for sufficiently large $\kapp$.
The continued one-site wave is spectrally stable for sufficiently large $\kapp$.
\end{theorem}
A proof and the coefficient calculation are given in Appendix~\ref{app:AC}.
For a lattice with constant coordination number $z$, $\sum_{j\sim o}z_j=z^2$ and the correction reduces to
$2V_GT_o/(D_G^3\kapp^2)$. For the two inequivalent Lieb centers, the expansion gives
\begin{align}
 \PP_{\rm Lieb,hub}(\kapp)&=\frac43\kapp+8+\frac{36}{\kapp^2}+O(\kapp^{-3}),\label{eq:liebAC1}\\
 \PP_{\rm Lieb,rim}(\kapp)&=\frac43\kapp+4-\frac{18}{\kapp^2}+O(\kapp^{-3}).\label{eq:liebAC2}
\end{align}
Thus the different hub and rim power curves have distinct anti-continuum expansions,
even after exact continuum matching.

\subsection{A spectral-index theorem for a positive wave}
Let us define the important stability-related operators:
\begin{equation}
 L_- =\kapp- D_G^{-1}\Delta_G-v^2,\qquad
 L_+ =\kapp- D_G^{-1}\Delta_G-3v^2.                         \label{eq:Lpm}
\end{equation}
Here $v^2$ denotes multiplication by $v_n^2$ at each site, and $\kapp$ multiplies the identity operator. These are the standard linearization operators~\cite{Kev2009}. For real lattice vectors $f,g$ we use $\langle f,g\rangle=\sum_n f_ng_n$.
Along a smooth branch, writing $v_\kapp=dv/d\kapp$, we have $L_+v_\kapp=-v$, and, provided $L_+$ is invertible,
\begin{equation}
 {\quad \PP_G'(\kapp)=-2V_G\langle v,L_+^{-1}v\rangle.\quad}
 \label{eq:vk}
\end{equation}
Where $L_+$ is invertible, a zero of the power slope (a VK threshold if the slope changes sign) is a zero of this scalar. Note that isolated symmetry-breaking kernels of $L_+$ may occur
while the \emph{symmetric} branch and its power derivative continue smoothly.

{To perform linear (spectral) stability analysis of the standing waves associated with Eq.~\eqref{e: Stationary-state eqn}, we linearize Eq.~\eqref{e: dnls after transform} around the steady state of $v_n$ with the following ansatz:
\begin{equation}\label{e: linearized ansatz}
U_n(\tau) = v_{n} + \epsilon\left[a_n(\tau) + i b_n(\tau)\right], \qquad \tau = Ct,
\end{equation}
where $a_n(\tau), b_n(\tau)$ are two real-valued functions and $|\epsilon| \ll 1$ is a small parameter.

Substitution of the ansatz \eqref{e: linearized ansatz} into Eq.~\eqref{e: dnls after transform} and collection of all pertinent terms on the order of $\mathcal{O}(\epsilon)$ yield the following linearized system:

\begin{equation}
 \partial_\tau a=L_-b,\qquad\partial_\tau b=-L_+a, \label{eq:linearization}
\end{equation}
where the two operators $L_{\pm}$ are given in Eq.~\eqref{eq:Lpm}, and the site subscript $n$ has been suppressed for brevity. We denote the physical-time eigenvalue by $\lambda$; perturbations are proportional to $e^{(\lambda/C)\tau}=e^{\lambda t}$. Thus the normalized growth rates plotted below are $\lambda/C$.
}

\begin{proposition}
Let $v$ be a strictly positive solution of the stationary
equation \eqref{e: Stationary-state eqn} on a finite,
connected lattice with homogeneous Dirichlet boundary
conditions. Assume that $L_+$ is invertible and
$\PP_G'\ne 0$, where the prime denotes differentiation
with respect to $\kapp$.

Then $L_-$ is positive semidefinite and has a simple
zero eigenvalue with corresponding eigenvector $v$.
Furthermore, all nonzero squared eigenvalues $\lambda^2$
of the linearization are real.

Let $n_-(L_+)$ denote the number of strictly negative
eigenvalues of $L_+$, counting multiplicity. Then
the number $N_{\rm real}$ of real eigenvalue pairs
$(\lambda,-\lambda)$ with $\lambda>0$, counting
multiplicity, is given by
\begin{equation}
N_{\rm real}=
\begin{cases}
n_-(L_+)-1, & \PP_G'>0,\\
n_-(L_+),   & \PP_G'<0.
\end{cases}
\label{eq:count}
\end{equation}

Since $\langle v,L_+v\rangle=-2\sum_n v_n^4<0$, $L_+$ has at least one negative eigenvalue. Consequently, the solution is spectrally stable if
and only if $L_+$ has precisely one negative eigenvalue
and $\PP_G'>0$. In particular, the Vakhitov--Kolokolov
(VK) criterion is sufficient to determine spectral
stability when $L_+$ has precisely one negative
eigenvalue. If $L_+$ has more than one negative
eigenvalue, the solution is spectrally unstable
irrespective of the sign of $\PP_G'$.
\label{prop:index}
\end{proposition}

We briefly discuss the relevant proof that stems from the
work of GSS~\cite{GSS} (see also~\cite{Kev2009,Pelinovsky2011})
in Appendix~\ref{app:index}.

Proposition~\ref{prop:index} excludes Hamiltonian--Hopf
quartets for the \emph{strictly positive} branches, but says nothing about sign-changing
flat-band states~\cite{ShiParker2026} or vortex branches~\cite{Law2008} that are not
considered herein.

\subsection{Continuum asymptotics and the existence of a transition}
For $d=2$, the limiting equation~\eqref{eq:continuum} possesses the Townes profile
$Q_2>0$, satisfying $-\Delta Q_2+Q_2-Q_2^3=0$. For a branch converging to the continuum ground state, the expected power limit is
\begin{equation}
 \begin{aligned}
 \PP_G(\kapp)\longrightarrow M_2=\int_{\RR^2}Q_2^2\,dx
 \simeq11.7008965,\qquad \kapp\downarrow0.        
 \end{aligned}
 \label{eq:townes}
\end{equation}
This leading-order result~\cite{townes} gives no information about the derivative. On the square and triangular
lattices the formal long-wave fourth-order expansion predicts
\begin{equation}
 \begin{aligned}
 &\PP_G(\kapp)=M_2-\frac{\kapp}{8}\|\Delta Q_2\|_2^2+o(\kapp),\\
 &\PP_G'(0^+)=-\frac18\|\Delta Q_2\|_2^2<0.   
 \end{aligned}
 \label{eq:2dfourth}
\end{equation}
The slope asymptotic in Eq.~\eqref{eq:2dfourth} presumes a differentiable remainder. For lattices with several sites per primitive cell, a higher-order expansion may require corrections to the sublattice profiles. The directly computed 2D slopes are negative at the smallest sampled $\kapp$ for all branches.

For $d=3$, letting $Q_3$ solve the corresponding cubic continuum stationary equation,
the common formal scaling is
\begin{equation}
 \begin{aligned}
 &\PP_G(\kapp)\sim M_3\kapp^{-1/2},\qquad
 M_3=\|Q_3\|_2^2\simeq18.89725,\\
 &\PP_G'(\kapp)\sim-\tfrac12M_3\kapp^{-3/2}<0.    
 \end{aligned}
 \label{eq:3dlimit}
\end{equation}
The slope asymptotic in Eq.~\eqref{eq:3dlimit} requires a differentiable continuum expansion. In contrast to the critical 2D case, the leading 3D power itself diverges as $\kapp\to0^+$.

\begin{proposition}[Conditional existence of a spectral stability transition]\label{prop:transition}
Suppose the positive isolated-site branch on a finite connected Dirichlet lattice continues smoothly from large $\kapp$ to some $\kapp_0>0$ at which $L_+$ is invertible and $\PP_G'(\kapp_0)<0$, with nondegeneracy away from isolated crossings. Then the branch is
spectrally stable for sufficiently large $\kapp$, spectrally unstable at $\kapp_0$,
and undergoes at least one stability transition in between.

\end{proposition}
Indeed, Theorem~\ref{thm:ac} gives stability at large $\kapp$; since
$\langle v,L_+v\rangle=-2\sum_n v_n^4<0$, the Hessian always has at least one
negative direction. At $\PP_G'<0$, Proposition~\ref{prop:index} gives
$N_{\rm real}=n_-(L_+)\ge1$. This establishes the asserted change under the stated
continuation conditions.

\section{Numerical Results}

\subsection{General Setup}
We impose homogeneous Dirichlet boundary conditions outside boxes containing $(2R+1)^d$ lattice cells (a conventional cubic cell for bcc and primitive cells for the other lattices). For the refined Lieb hub calculations we instead use a physically square, reflection- and quarter-turn-symmetric box, as described below. Positive profiles are computed by Newton iteration and continuation in $\kapp$. Slopes are obtained by solving the differentiated stationary equation, rather than by finite differences. The two-dimensional computations use 444 frequencies per branch from $\kapp=0.07$ through $4.50$ in steps of $0.01$. The three-dimensional computations use a grid from $0.35$ to $4.50$ and 27 lower-frequency points from $0.34$ down to $0.08$, with larger boxes as profiles broaden. Refined turning points are obtained separately by root finding.
\begin{table*}[htbp]\centering\small
\caption{Representative convergence checks of the VK turning-point location. Values in the last column
are finite-domain estimates, not interval-enclosed infinite-volume values.}
\begin{tabular}{llcc}\toprule
Dimension & Lattice & Smaller-box $\kapp_*$ & Larger-box $\kapp_*$\\\midrule
2D & Square & 0.998438789 ($R=12$) & 0.998438798 ($R=44$)\\
2D & Triangular & 1.056559722 ($R=12$) & 1.056559810 ($R=44$)\\
2D & Honeycomb & 0.885976197 ($R=12$) & 0.885976197 ($R=44$)\\
2D & Kagome & 0.987110875 ($R=12$) & 0.987110875 ($R=44$)\\
2D & Lieb rim & 0.624916388 ($R=12$) & 0.624916388 ($R=44$)\\\midrule
3D & Simple cubic & 0.996686656 ($R=16$) & 0.996686656 ($R=24$)\\
3D & BCC & 0.969530589 ($R=16$) & 0.969530589 ($R=24$)\\
3D & FCC & 0.986945433 ($R=16$) & 0.986945434 ($R=24$)\\
3D & Diamond & 0.976966669 ($R=16$) & 0.976966669 ($R=24$)\\
3D & Pyrochlore & 1.113611843 ($R=16$) & 1.113611843 ($R=24$)\\\bottomrule
\end{tabular}\label{tab:convroots}
\end{table*}
The $\kapp=0.07$ 2D powers and tangent slopes were recomputed up to $R=64$;
for all branches the $R=40$ and $R=64$ results agree to at least nine digits in power.
The 3D pyrochlore VK computation at $R=24$ contains $4\times49^3=470{,}596$
unknowns. At the lowest sampled 3D frequency $\kapp=0.08$, we enlarged each box
by another four cell layers, obtaining relative changes of order $10^{-7}$ in power
and tangent slope. Table~\ref{tab:convroots} illustrates convergence of the turning-point frequencies under box enlargement; the small-frequency checks described above address a separate regime.

\subsection{Two-dimensional comparison}
\begin{figure}[htbp]\centering
\includegraphics[width=.98\linewidth]{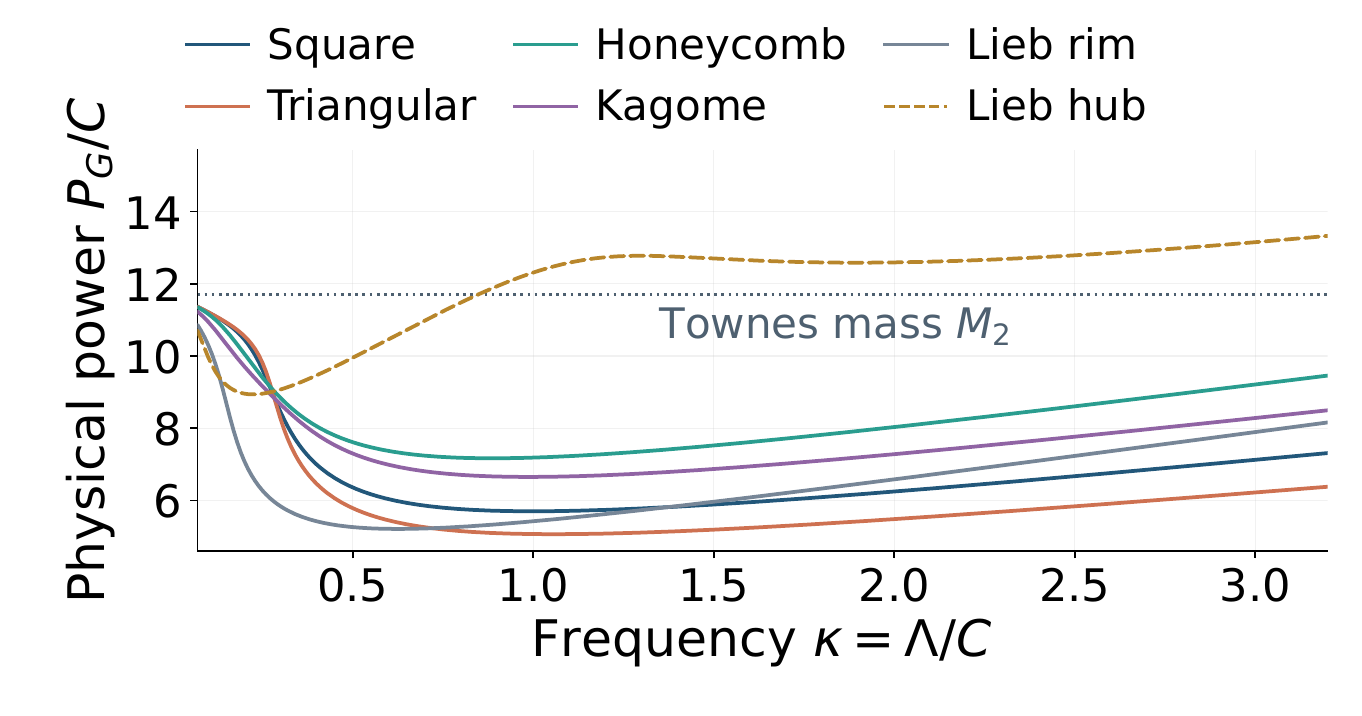}
\caption{Dense physical 2D power curves, in exactly matched continuum units; the horizontal dotted
line marks the common Townes mass. Six different site-centered families are displayed, including
both inequivalent Lieb center types. The word ``site-centered'' describes continuation from
one excited vertex, not a global minimization property.}\label{fig:power2}
\end{figure}

\begin{figure}[htbp]\centering
\includegraphics[width=.98\linewidth]{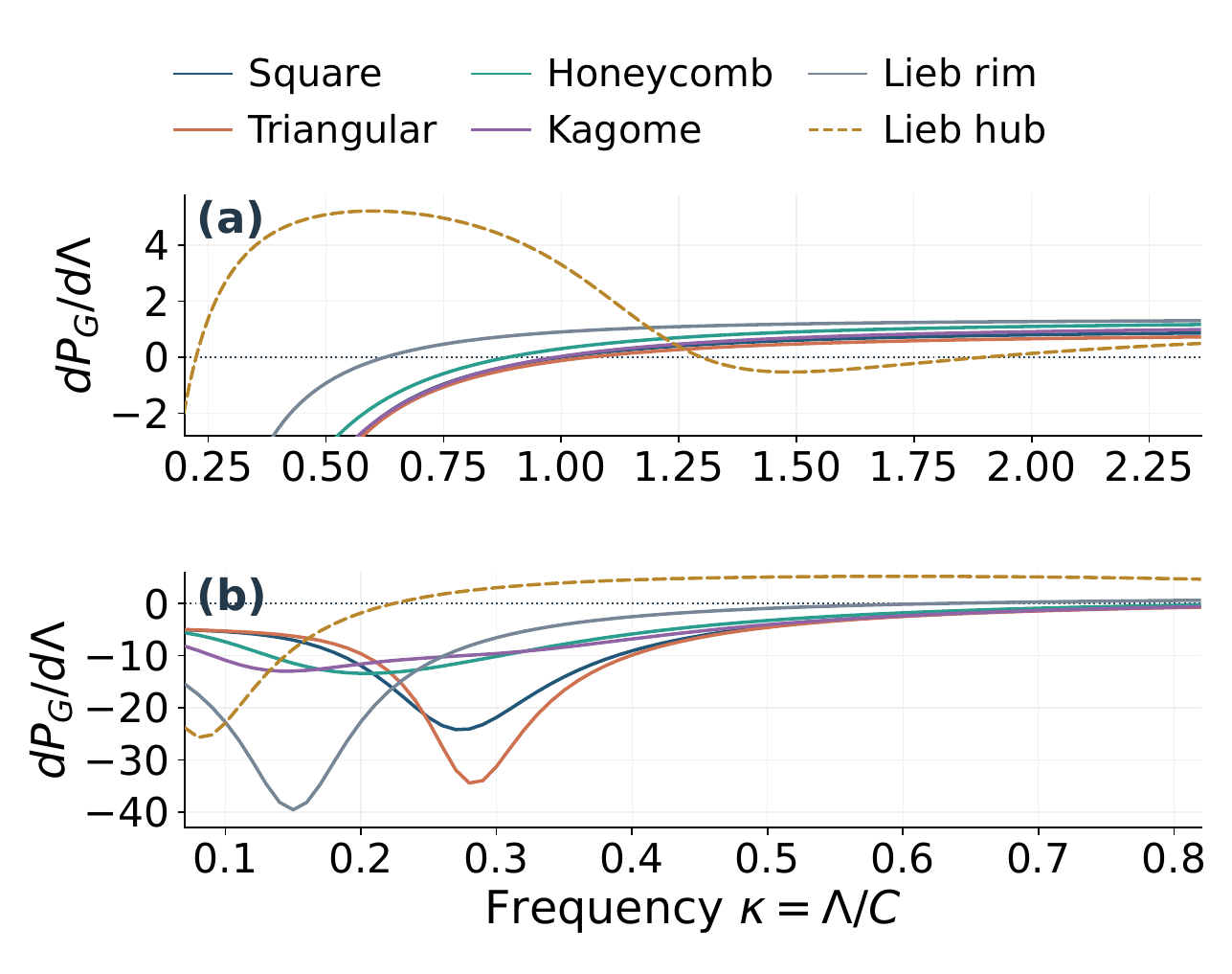}
\caption{The 2D VK slopes $dP_G/d\Lambda=\PP_G'(\kapp)$, obtained from the differentiated
stationary equation. Panel (a) resolves the zeros near the VK thresholds, while
panel (b) uses an expanded negative scale (down to $-43$) to display the entire
continuum-side derivative excursion without clipping. Both use the same 444-point
frequency grids as Fig.~\ref{fig:power2}. The Lieb hub has three slope zeros.}\label{fig:slope2}
\end{figure}

The physical normalization provides a common Townes-power reference, while the finite-$\kapp$
profiles retain pronounced geometry dependence. Figure~\ref{fig:power2} compares all
six branches (the four regular/homogeneous geometries and the two Lieb centers).
Figure~\ref{fig:slope2} plots directly the derivatives/slopes associated with the
VK criterion and compares them to $0$. {In addition, we note that Table~\ref{tab:vk2} provides the specific details of the VK frequency $\kapp_{*}$ and the minimum $\mathcal{P}_G(\kapp_*)$ for the branch associated with each 2D lattice.}

\begin{table}[htbp]\centering\small
\caption{2D primary VK minima in common continuum units, excluding the two additional hub extrema
reported separately in Table~\ref{tab:lieb-events}.}
\begin{tabular}{lrr}\toprule
Branch & $\kapp_*=\Lambda_*/C$ & $\PP_G(\kapp_*)$\\\midrule
Square & 0.998438798 & 5.701251962\\
Triangular & 1.056559810 & 5.066786678\\
Honeycomb & 0.885976197 & 7.168754824\\
Kagome & 0.987110875 & 6.652551051\\
Lieb rim & 0.624916388 & 5.212425480\\
Lieb hub (lower-frequency minimum) & 0.223872253 & 8.939134708\\\bottomrule
\end{tabular}\label{tab:vk2}
\end{table}
For the square, triangular, honeycomb, and Kagome
lattices, numerical computations of the eigenvalues
of $L_+$ at selected parameter values on both sides
of the minimum of the power curve yield $n_-(L_+)=1$.
Hence, in accordance with Eq.~\eqref{eq:count},
the observed stability transition is consistent with
the VK criterion: the branch is
spectrally unstable for $\PP_G'<0$, featuring one
real eigenvalue pair, and spectrally stable for
$\PP_G'>0$. The transition is associated with an
eigenvalue pair passing through the origin as the
slope of the power curve changes sign.

\subsection{The Lieb lattice: three VK extrema yet five stability switches}

The Lieb unit cell has one degree-four hub and two equivalent degree-two rims.  The hub-centered branch is initiated at the crossing of four nearest-neighbor bonds; the rim-centered branch is initiated at a site halfway between two hubs.   Their inequivalence follows from their different coordination numbers; symmetry-equivalent centers give identical branches by Proposition~\ref{prop:orbit}. Positivity of the
stationary state guarantees $L_-\ge0$, so Proposition~\ref{prop:index} gives an especially
transparent test: every additional negative direction of $L_+$ induces one further real growing pair.

We computed the hub-centered state in the reflection- and quarter-turn-symmetric subspace of physical Lieb boxes, while evaluating the eigenvalues on the full lattice, without symmetry restrictions. Here the physical coordinates satisfy $|x|,|y|\leq 2R$ in units of the nearest-neighbor distance.

The refined hub thresholds converge under enlargement from $R=12$ to $20$ and $28$; the full $R=28$ box
contains 9,633 amplitudes.

\begin{figure}[htbp]\centering
\includegraphics[width=.98\linewidth]{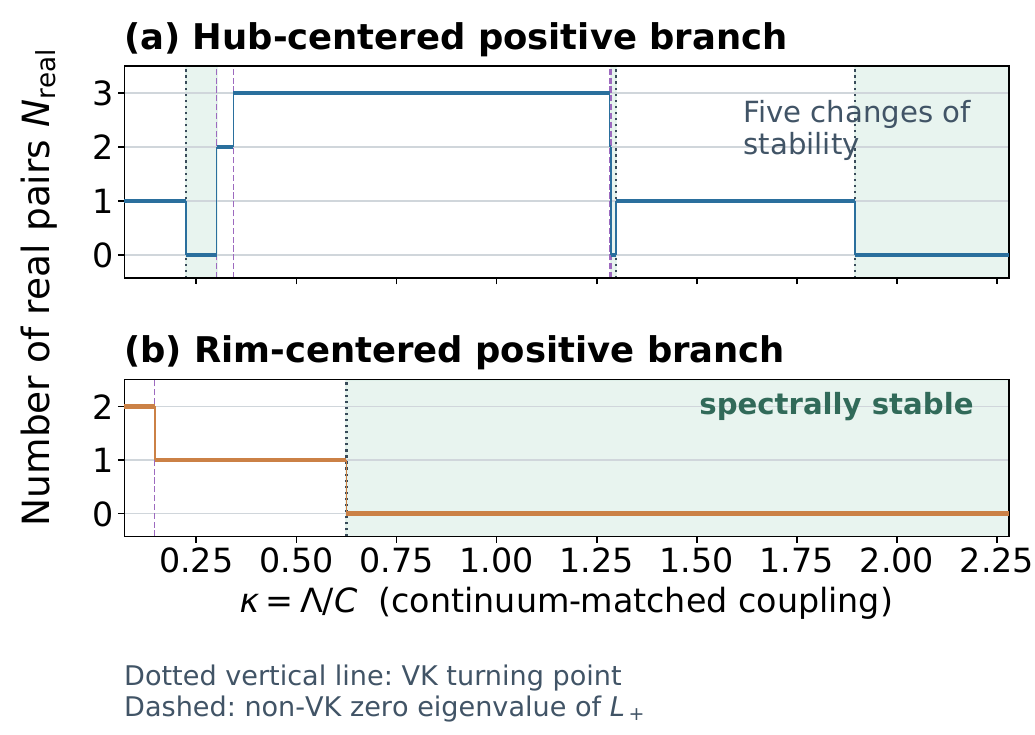}
\caption{Resolved number of positive real Bogoliubov eigenvalue pairs for the hub-centered
and rim-centered Lieb solitons, from the negative-eigenvalue count of $L_+$ and its numerically located
crossings. Shaded strips mark spectrally stable intervals (zero growing pairs).
Dotted vertical lines denote VK roots; dashed lines denote independent zero crossings of
$L_+$. The narrow intermediate hub stability interval lies close to $\kapp=1.29$.}
\label{fig:indexlieb}
\end{figure}

\begin{table*}[htbp]\centering\small
\caption{Resolved hub-centered Lieb spectral events, ordered by increasing $\kapp$.
The third column gives the number of real eigenvalue pairs with positive growth rates immediately before and after each crossing.
An arrow involving zero changes the stable/unstable classification; an arrow between positive
counts does not. These are finite-domain numerical estimates.}
\begin{tabular}{@{}rllc@{}}\toprule
$\kapp$ & Mechanism & Change in real pairs & Stability switch?\\\midrule
0.223872253 & VK local minimum & $1\to0$ & \textbf{Yes}\\
0.300751691 & Double $L_+$ zero, transverse & $0\to2$ & \textbf{Yes}\\
0.342917571 & Single $L_+$ zero & $2\to3$ & No\\
1.282061434 & Single $L_+$ zero & $3\to2$ & No\\
1.285251549 & Double $L_+$ zero, transverse & $2\to0$ & \textbf{Yes}\\
1.298076729 & VK local maximum & $0\to1$ & \textbf{Yes}\\
1.895566322 & VK local minimum & $1\to0$ & \textbf{Yes}\\\bottomrule
\end{tabular}\label{tab:lieb-events}
\end{table*}
Table~\ref{tab:lieb-events}, together with Proposition~\ref{prop:index}, identifies the following numerically stable intervals of the hub branch (within the investigated range $0.07\leq\kapp\leq4.5$):
\begin{equation}
\begin{aligned}
 0.223872253&<\kapp<0.300751691,\\
 1.285251549&<\kapp<1.298076729,\\
 1.895566322&<\kapp\leq4.5.
\end{aligned}
\label{eq:hubstable}
\end{equation}
The intervening unstable intervals have one, two, or three growing real eigenvalue pairs, as specified in Table~\ref{tab:lieb-events}. The intermediate stable interval has width approximately $0.01282518$, so insufficient frequency resolution can miss it. In the investigated range there are five stability switches. The extra $L_+$ zero crossings are
possible symmetry-breaking bifurcation points; while actual asymmetric solution branches
have not been continued here, they represent an interesting direction for further study.
Figure~\ref{fig:indexlieb} shows the number of real eigenvalue pairs as a function of frequency for the hub- and rim-centered branches, highlighting their stable intervals. A central finding is that the positive hub-centered branch in this degree-dependent graph-Laplacian DNLS has three power extrema and four additional $L_+$ crossings. This produces a stability diagram that cannot be inferred from the VK slope alone. The two power minima at $\kapp\simeq1.89557$ and $0.22387$ mark transitions from stability to instability as $\kapp$ decreases.

\begin{figure}[htbp]\centering
\includegraphics[width=.98\linewidth]{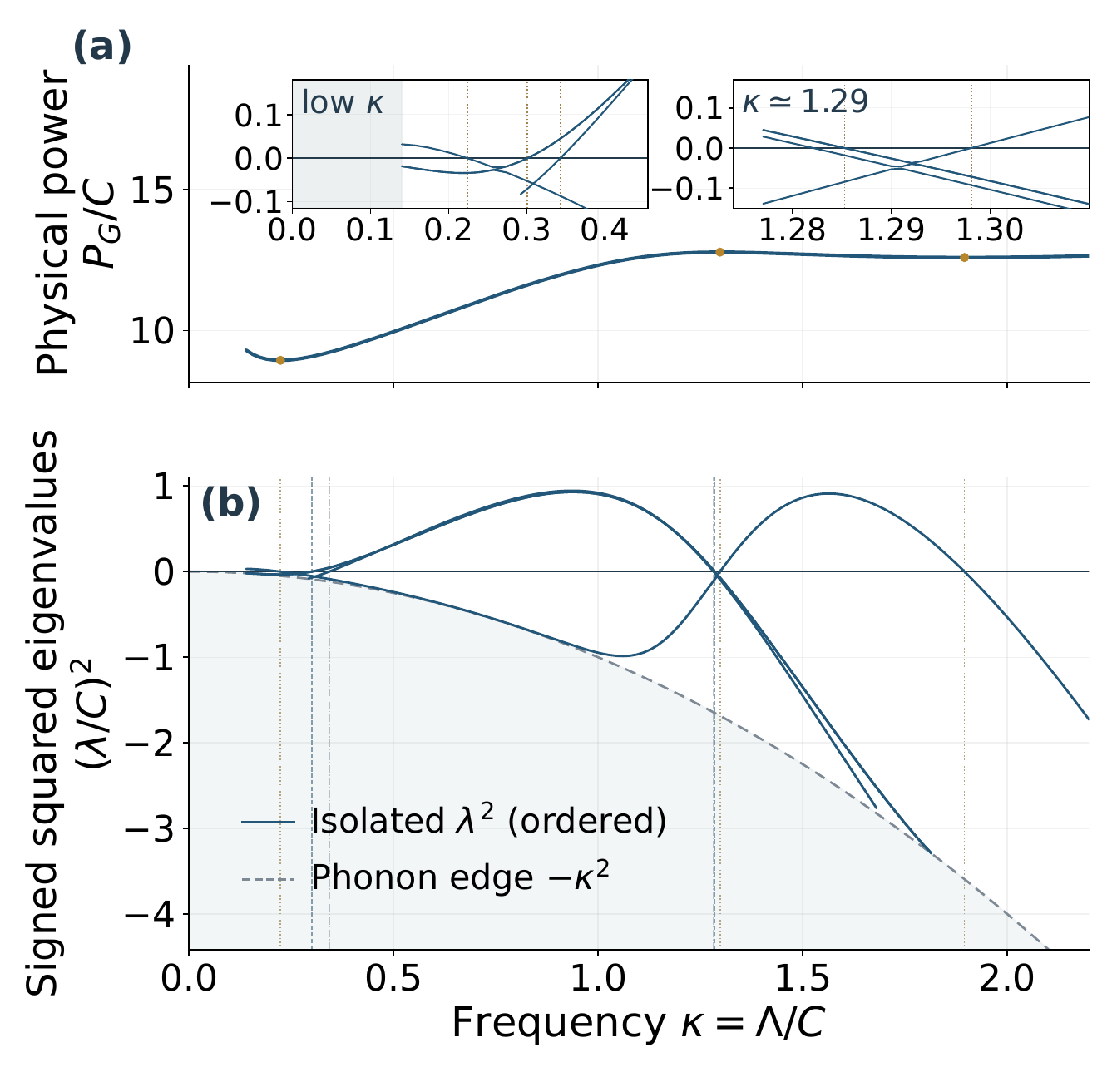}
\caption{The hub-centered Lieb branch.  (a) Power, with the three VK
extrema marked by circles.  The two insets show the signed squared eigenvalues
at small frequency (left) and near the narrow stable interval around
$\kapp=1.29$ (right).  In the left inset the interval $0\le\kapp<0.14$ is
shaded, since the present spectral data start at $\kapp=0.14$.
(b) The ordered isolated eigenvalues $(\lambda/C)^2$ of the full Bogoliubov
problem on the $R=16$ symmetric Lieb box.  Positive values correspond to real
unstable pairs; negative values correspond to imaginary pairs.  All isolated
eigenvalues are drawn in the same color.  The dashed curve gives the
infinite-lattice phonon band edge $-\kapp^2$.  Dotted lines mark VK extrema,
dashed lines the double transverse crossings and dash-dotted lines the
simple transverse crossings.}
\label{fig:hubgrowth}
\end{figure}
The numerical eigensolver supplies the largest isolated squared eigenvalues in the gap above the phonon band edge at each sampled frequency (excluding the phase zero mode).  Their order changes at degeneracies, and a particular eigenvalue
can disappear as the corresponding eigenvalue reaches the phonon band.  The
curves in Fig.~\ref{fig:hubgrowth}(b) should therefore be interpreted as ordered
spectral values. The insets in Fig.~\ref{fig:hubgrowth}(a) resolve the boundaries of the first and intermediate stability intervals in Eq.~\eqref{eq:hubstable}.

In addition to computing $n_-(L_+)$, we independently diagonalized the sparse
non-self-adjoint product $-L_-L_+$ on a 4,961-site symmetric physical Lieb box;
its positive eigenvalues are the squared normalized growth rates $(\lambda/C)^2$. {For completeness,
Table~\ref{tab:bdghub} summarizes the relevant numerical results on computing the hub spectra, combining
the VK slope, the corresponding index count and the instability growth rate when the latter exists
in line with the intervals of Eq.~\eqref{eq:hubstable}}.

\begin{table}[htbp]\centering\small
\caption{Independent hub Bogoliubov spectra ($R=20$, 4,961 physical Lieb sites).
The reported rates are positive $\lambda/C$ values (multiplicity is indicated).}
\begin{tabular}{rrrrl}\toprule
$\kapp$ & $\PP_G'(\kapp)$ & $n_-(L_+)$ & $N_{\rm real}$ & Positive real growth rates\\\midrule
2.100 & $+0.25597$ & 1 & 0 & none\\
1.700 & $-0.29664$ & 1 & 1 & $0.853636$\\
1.295 & $+0.02101$ & 1 & 0 & none\\
1.280 & $+0.13040$ & 4 & 3 & $0.108006,\;0.169358\ (\times2)$\\
1.200 & $+0.89955$ & 4 & 3 & $0.643633,\;0.646034\ (\times2)$\\
0.340 & $+3.83797$ & 3 & 2 & $0.203122\ (\times2)$\\
0.295 & $+2.92206$ & 1 & 0 & none\\
0.220 & $-0.25160$ & 1 & 1 & $0.047415$\\\bottomrule
\end{tabular}\label{tab:bdghub}
\end{table}
The four non-VK hub thresholds are insensitive to enlargement from $R=12$ to $20$ and $28$ at the displayed precision.
The three VK thresholds are independently reproduced on larger physical boxes.
This is strong finite-size evidence, not an infinite-volume spectral enclosure.

\subsubsection{The separate rim-centered branch}
The rim-centered state is numerically spectrally stable for $\kapp>0.624916388$ in the sampled range, and has one real
growing pair for $0.146045502<\kapp<0.624916388$.
The change of stability at $\kapp=0.624916388$ takes place on account of a VK monotonicity change.
Below $\kapp\simeq0.146045502$, a second real pair is found down to the lower sampled frequencies. The additional crossing increases the number of unstable modes.
\begin{equation}
 \begin{array}{c|c|c}
 \text{rim }\kapp\text{ interval}&N_{\rm real}&\text{spectral classification}\\\hline
 (0.07,0.146045502)&2&\text{unstable}\\
 (0.146045502,0.624916388)&1&\text{unstable}\\
 (0.624916388,4.50]&0&\text{stable}
 \end{array}                                                         \label{eq:rimcount}
\end{equation}
The additional rim $L_+$ zero is
$\kapp=0.1460455015\ldots$ on both $R=24$ (7,203 sites) and $R=32$ (12,675 sites).
Direct Bogoliubov calculations yield zero, one and two growing
pairs at representative frequencies $\kapp=0.7,0.3,0.13$, respectively.
The two inequivalent center branches and the independent transverse instability
channels account for the  rich Lieb stability diagram. The resulting stability diagram is a central finding of the present work.

\subsection{Three-dimensional comparison}

\begin{figure}[htbp]\centering
\includegraphics[width=.98\linewidth]{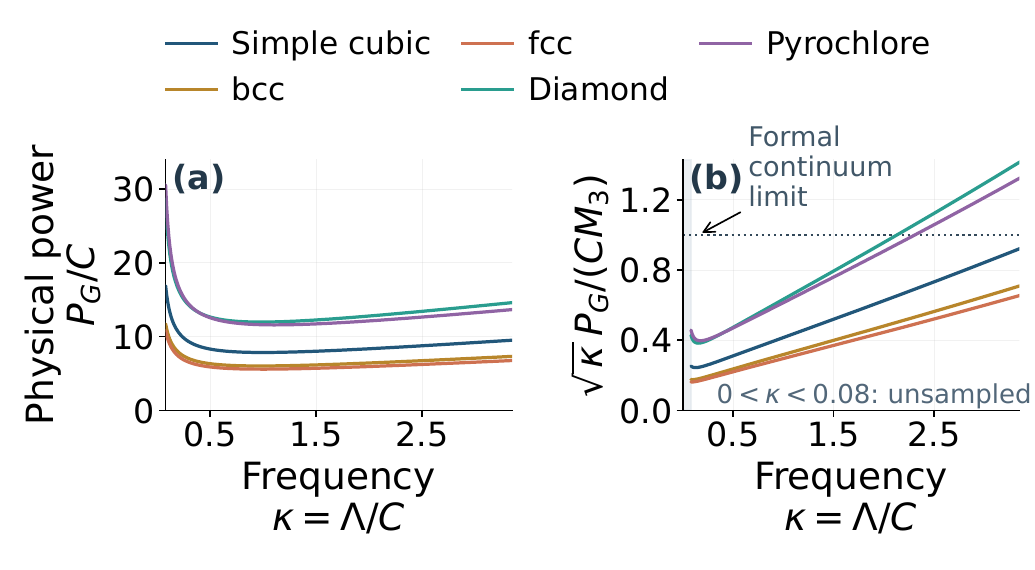}
\caption{Continuum-matched 3D comparison. (a) Physical powers $\PP_G=P_G/C$
from direct stationary-state computations. (b) The \emph{same data} multiplied by
$\sqrt{\kapp}/M_3$, where $M_3=\|Q_3\|_2^2\simeq18.89725$;
the common continuum prediction is the horizontal line at $1$.
The shaded
interval $0<\kapp<0.08$ contains no computed points.}

\label{fig:power3}
\end{figure}

\begin{figure}[htbp]\centering
\includegraphics[width=.98\linewidth]{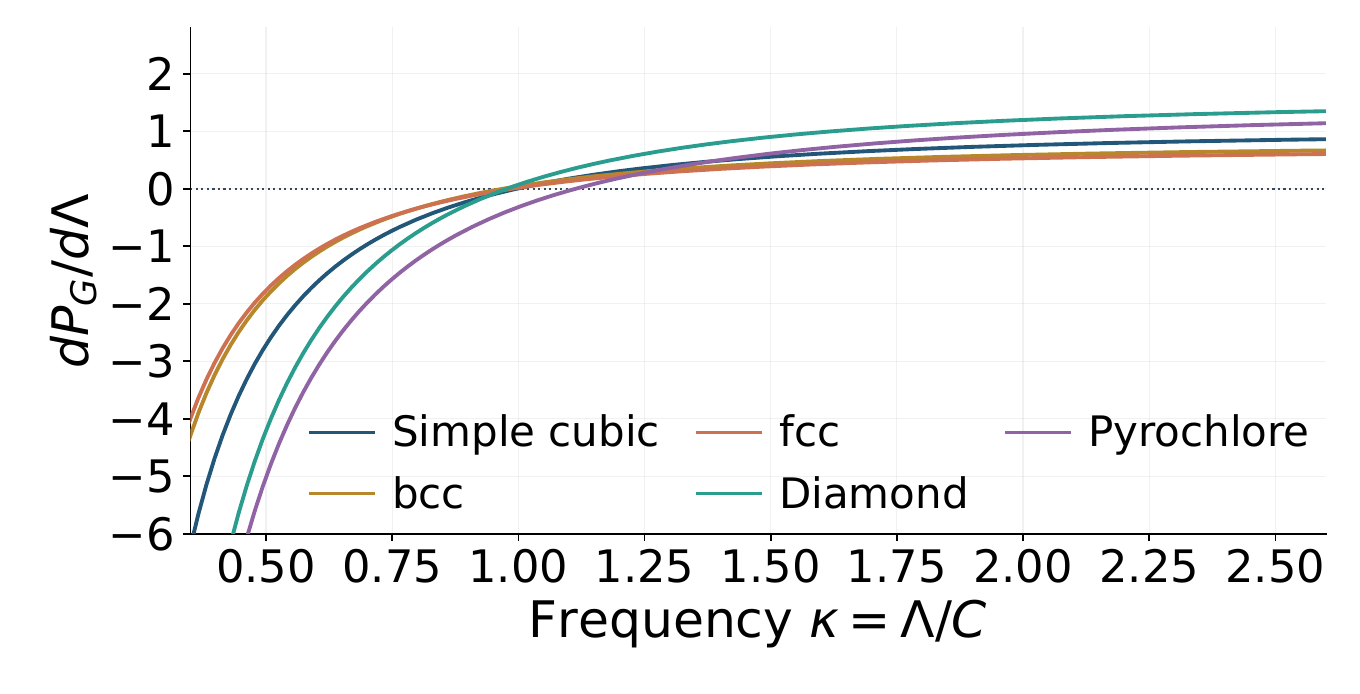}
\caption{The five 3D VK slopes $dP_G/d\Lambda=\PP_G'(\kapp)$, obtained by
solving the differentiated stationary equation rather than finite differences.
The frequency-resolved curves locate the crossings around $\kapp=1$; the plot shows the near-threshold range, not the lowest-frequency data.}

\label{fig:slope3}
\end{figure}

We now turn to our five examples of three-dimensional lattices.
The cubic continuum NLS is $L^2$-supercritical in three dimensions, so for branches approaching the continuum ground state the expected power diverges like $M_3/\sqrt{\kapp}$ as $\kapp\to0^+$.
The common leading coefficient follows from the physical site-volume weight:
if $v_n\sim\sqrt{\kapp}Q_3(\sqrt{\kapp}x_n)$, then
\begin{equation}
\begin{aligned}
&\PP_G(\kapp)=V_G\sum_n v_n^2
\sim V_G\frac{1}{V_G}\kapp^{1-3/2}\int_{\mathbb R^3}Q_3^2\,dx
=\frac{M_3}{\sqrt{\kapp}}, \\
&\frac{\sqrt{\kapp}\PP_G(\kapp)}{M_3}\longrightarrow1.
\end{aligned}
\label{eq:3dcommonratio}
\end{equation}
The five lattices have the common formal asymptotic continuum limit.
The different values shown at finite $\kapp$ in Fig.~\ref{fig:power3}
arise from lattice corrections and finite-frequency effects.
The computed minima and derivatives for five 3D lattices are collected in
Table~\ref{tab:vk3} and Figs.~\ref{fig:power3}--\ref{fig:slope3}.
\begin{table}[htbp]\centering\small
\caption{Finite-domain numerical estimates of 3D VK minima with matched continuum dispersion and physical power.}
\begin{tabular}{lrr}\toprule
Lattice & $\kapp_* =\Lambda_*/C$ & $\PP_G(\kapp_*)$\\\midrule
Simple cubic & 0.996686656 & 7.852153414\\
BCC & 0.969530589 & 6.021736215\\
FCC & 0.986945434 & 5.591271373\\
Diamond & 0.976966669 & 11.972852514\\
Pyrochlore & 1.113611843 & 11.591097798\\\bottomrule
\end{tabular}\label{tab:vk3}
\end{table}

Our computations show that the finite-domain convergence at the plotted frequencies is strong, while the
approach to the universal asymptotic coefficient is slower and remains incomplete due to the significant
expense of associated computations. Nevertheless, the stability picture is in this case
rather similar across all five example lattices. More specifically, the computed power-frequency curves each exhibit a single local minimum in the sampled range. Table~\ref{tab:vk3} gives the corresponding critical frequencies.
Computing the eigenvalues of $L_+$ at representative points $\kapp=0.45,1.2,2.0$ yields $n_-(L_+)=1$ for
all five 3D branches. Their observed VK minima are therefore consistent with the
standard one-real-pair stability transition. The pyrochlore minimum is consistent with the transition reported in Ref.~\cite{PalmeroRamos2026} (at frequency approximately $1.12$ for unit coupling and unit cubic coefficient); our comparison places it alongside the other lattices using the common normalization.

\section{Conclusions and Future Challenges}
We have examined the dependence of the fundamental DNLS solitary wave ---in the
focusing cubic case--- on
the underlying lattice geometry in two and three dimensions.  The imposed
normalization was designed so that the long-wave dispersion be the same for every lattice in a
given dimension.  The resulting VK thresholds retain a clear
dependence on the local connectivity of the graph.  The calculations also show
that the numerical proximity of the square-lattice threshold to $\Lambda=C$
is resolved as a small but finite difference in the converged numerical estimates. The thresholds vary across the other lattices, although most of the computed power curves have the same qualitative form.

The anti-continuum expansion provided us with a convenient starting point for the
analysis.  Its coefficients can be written in terms of vertex degrees and the
number of triangles through the excited site.  At the other endpoint, the
continuum scaling gives the expected Townes power in two dimensions and the
inverse-square-root dependence on frequency in three dimensions.  A full proof
of the slope on the continuum side requires differentiable remainder estimates,
especially for lattices with several sites per primitive cell.  The numerical
branches have been checked under enlargement of their computational domains;
the continuum asymptotic regime is less accessible in the three-dimensional
computations than in the two-dimensional ones. The AC expansion establishes a positive power slope and spectral stability near that limit. At the smallest computed frequencies all branches have negative slopes, consistent with instability there when the hypotheses of Proposition~\ref{prop:index} hold.

The Lieb lattice was a distinguishing feature of our study, presenting a particularly rich stability diagram.  Its degree-four hub and degree-two rim were identified as supporting different families
of site-centered solitary waves.  On the hub branch we found three VK turning
points and two additional stability switches.  Two further crossings were found to
change the number of unstable eigenvalue pairs
without changing the stability classification.  The rim branch has one VK
stability switch and an additional unstable pair at lower frequency.  The
positive-state index formula provides a direct account of these observations.
The different sites in Kagome and pyrochlore belong to a single symmetry orbit;
changing the unit-cell label of the excited site consequently gives equivalent
branches for the uniform infinite lattice. These latter lattices bear
intriguing additional features such as flat bands and compact nonlinear
modes associated with the flat band in 2D~\cite{VicencioJohansson2013,ShiParker2026} and 3D~\cite{PalmeroRamos2026},
respectively, however, for site-centered waveforms their qualitative structure resembles that
of square and cubic lattices with a single power minimum, as the frequency is varied.

Several aspects of our observations deserve further consideration. A rigorous continuation of the positive branches over the full frequency range, together with control of the linearized spectra, would establish whether the single stability transition observed for most lattices is unique. The additional zero eigenvalues of $L_+$ on the Lieb branches suggest investigating possible asymmetric stationary states and their bifurcations. It would also be useful to connect the present stability diagram to compact and other localized excitations supported by flat-band lattices, for which positivity and the spectral index used here need not apply.

\appendix
\section{Proof of the anti-continuum formula}\label{app:AC}
Let $o$ be the initially excited site, $z_o$ the number of its nearest neighbors, $z_j$ the number of nearest neighbors of site $j$, and $T_o$ the number of triangles containing $o$, as in Theorem~\ref{thm:ac}. For example, $z_o=4$ on the Lieb hub and $z_o=2$ on the Lieb rim. Set $v=\sqrt{\kapp}\,w$ and $t=(D_G\kapp)^{-1}$. Equation~\eqref{e: Stationary-state eqn} becomes $w-w^3-t\Delta_Gw=0$. At $t=0$, the solution $w=e_o$ has amplitude one at $o$ and zero elsewhere. The derivative of the stationary equation with respect to $w$ at this state is diagonal, with entry $-2$ at $o$ and $1$ elsewhere, and is invertible on $\ell^2(G)$. The analytic implicit-function theorem therefore gives a unique nearby branch of the form
\begin{equation}
 w=e_o+ta+t^2b+t^3c+O(t^4).
\end{equation}
Comparing coefficients of successive powers of $t$ gives
\begin{align*}
 a_o&=\frac{z_o}{2},& a_j&=1\quad(j\sim o),\\
 a_j&=0\quad(j\not\sim o,\ j\ne o),\\
 b_o&=-\frac{z_o^2}{8}-\frac{z_o}{2},&
 b_j&=\frac{z_o}{2}+s_{oj}-z_j\quad(j\sim o),
\end{align*}
where $s_{oj}$ counts the common neighbors of sites $o$ and $j$. Each triangle through $o$ contributes twice to $\sum_{j\sim o}s_{oj}$, so this sum equals $2T_o$. At third order the center coefficient is
\begin{equation}
 c_o=\frac{z_o^3}{16}+\frac{z_o^2}{4}-T_o+\frac12\sum_{j\sim o}z_j.
\end{equation}
Squaring and summing the expansion, the coefficient of $t^2$ cancels, and we obtain
\begin{equation}
 \sum_n w_n^2=1+z_ot+\left(z_o^2-\sum_{j\sim o}z_j+2T_o\right)t^3+O(t^4).
\end{equation}
Since $\PP_G=V_G\kapp\sum_n w_n^2$, this gives Eq.~\eqref{eq:AC}.

For sufficiently small positive $t$, $w_o>0$ and all other amplitudes are uniformly small. The stationary equation on the remaining sites is a linear equation for those amplitudes with positive diagonal $1+tz_j-w_j^2$, nonpositive off-diagonal entries, and a nonnegative source from the center. Its inverse is nonnegative for sufficiently small $t$ (by a convergent Neumann series); connectivity makes the amplitudes strictly positive. At $t=0$ the scaled operator $L_+/\kapp$ has exactly one negative eigenvalue, $-2$, and the rest of its spectrum is at $1$. Likewise, $L_-/\kapp$ has a simple zero eigenvalue and the rest of its spectrum is at $1$. These spectral gaps and $L_-v=0$ persist for small $t$. The positive power slope removes the single negative direction from the real-pair count, as in Appendix~\ref{app:index}; the same argument applies on $\ell^2(G)$ near the AC limit because the operators remain bounded with gaps away from zero on the relevant subspaces. This proves spectral stability for sufficiently large $\kapp$.

\section{Proof of the positive-state index formula}\label{app:index}
We give the proof for the finite connected Dirichlet lattice of Proposition~\ref{prop:index}. For real lattice vectors $f,g$, we use the inner product $\langle f,g\rangle=\sum_n f_ng_n$. The equation $L_-v=0$ and positivity of the stationary profile give, for any real vector $f$,
\begin{equation}
 \langle f,L_-f\rangle=\frac{1}{2D_G}\sum_n\sum_{m\sim n}v_nv_m
 \left(\frac{f_n}{v_n}-\frac{f_m}{v_m}\right)^2\geq0,
\end{equation}
where both indices run over sites inside the finite domain. The Dirichlet diagonal terms are already accounted for by $L_-v=0$. Equality requires $f_n/v_n$ to be constant on connected sites, hence $L_-$ has a simple zero eigenvalue with eigenvector $v$.

For a nonzero eigenvalue $\lambda$, the linearized equations give $\langle a,v\rangle=0$ and $(\lambda/C)^2a=-L_-L_+a$. On the subspace of vectors orthogonal to $v$, $L_-$ is positive definite. Writing $a=L_-^{1/2}b$ with $b$ in this subspace yields
\begin{equation}
 (\lambda/C)^2b=-L_-^{1/2}L_+L_-^{1/2}b.
\end{equation}
The operator on the right is self-adjoint, so the squared eigenvalues are real. Since the transformation by $L_-^{1/2}$ is invertible on this subspace, the number of positive squared eigenvalues equals the maximum dimension of a subspace on which the quadratic form $\langle y,L_+y\rangle$ is strictly negative for every nonzero vector $y$ satisfying $\langle y,v\rangle=0$.

It remains to relate this number to the ordinary negative eigenvalue count $n_-(L_+)$. Let $q=\langle v,L_+^{-1}v\rangle$. If $q\ne0$, every vector $x$ can be decomposed as
\begin{equation}
 x=y+cL_+^{-1}v,\qquad
 c=\frac{\langle v,x\rangle}{q},\qquad \langle v,y\rangle=0.
\end{equation}
The cross term vanishes because $\langle y,L_+(L_+^{-1}v)\rangle=\langle y,v\rangle=0$. Consequently,
\begin{equation}
 \langle x,L_+x\rangle=\langle y,L_+y\rangle+c^2q.
\end{equation}
Imposing the orthogonality condition therefore removes exactly one negative direction if $q<0$, and removes none if $q>0$. By Eq.~\eqref{eq:vk}, $q<0$ is equivalent to $\PP_G'>0$. This yields Eq.~\eqref{eq:count}. The formula applies away from $\PP_G'=0$ and zero eigenvalues of $L_+$; at such crossings the counts on the two sides are evaluated separately.

\bibliographystyle{apsrev}
\bibliography{lit}

\end{document}